\documentclass[aps,prl,reprint,superscriptaddress,longbibliography,floatfix]{revtex4-2}
\usepackage{upgreek}
\usepackage{amsmath,amssymb,bm}
\usepackage{graphicx}
\usepackage{xcolor}
\usepackage{hyperref}
\hypersetup{colorlinks=true,citecolor=blue,linkcolor=blue,urlcolor=blue}

\newcommand{\wz}{\omega_0}
\newcommand{\kc}{k_{\rm c}}
\newcommand{\kB}{k_{\rm B}}
\newcommand{\cs}{c_{\rm s}}
\newcommand{\GA}{\Gamma_{\rm A}}
\newcommand{\GN}{\Gamma_{\rm N}}
\newcommand{\OA}{\Omega_{\rm A}}
\newcommand{\ON}{\Omega_{\rm N}}
\newcommand{\vA}{v_{\rm A}}
\newcommand{\sabs}{s_{\rm abs}}
\newcommand{\um}{\upmu\text{m}}

\begin{document}
\raggedbottom

\title{Amplification and self-oscillation of surface acoustic waves driven by antimagnons}

\author{Hanchen Wang}
\email{hanchen.wang@mat.ethz.ch}
\affiliation{Department of Materials, ETH Zurich, 8093 Zurich, Switzerland}
\author{Artim L. Bassant}
\affiliation{Institute for Theoretical Physics, Utrecht University, Princetonplein 5, 3584 CC Utrecht, The Netherlands}
\author{Sanchar Sharma}
\affiliation{Departamento de F\'{\i}sica Te\'orica de la Materia Condensada, Universidad Aut\'onoma de Madrid, E-28049 Madrid, Spain}
\affiliation{Condensed Matter Physics Center (IFIMAC), Universidad Aut\'onoma de Madrid, E-28049 Madrid, Spain}
\affiliation{Institute for Theoretical Physics, Utrecht University, Princetonplein 5, 3584 CC Utrecht, The Netherlands}
\author{Rembert A. Duine}
\affiliation{Institute for Theoretical Physics, Utrecht University, Princetonplein 5, 3584 CC Utrecht, The Netherlands}
\affiliation{Department of Applied Physics, Eindhoven University of Technology, P.O. Box 513, 5600 MB Eindhoven, The Netherlands}

\date{\today}

\begin{abstract}
Antimagnons are the negative-energy spin waves of a magnet that spin-orbit torque holds against its field, and the torque sustains them as an incoherent gas. We show that a surface acoustic wave (SAW) turns this gas into a wave-vector-selective and field-tunable source of acoustic gain. The SAW branch crosses the inverted antimagnon dispersion at exactly one wave vector, so the magnetoelastic coupling selects a single antimagnon and creates phonon-antimagnon pairs. For a CoFeB/Pt pad on LiNbO$_3$, closed-form theory and coupled-mode calculations predict three effects. First, the current turns the acoustic absorption of the pad into gain, which rises steeply relative to this absorption as the torque approaches the critical torque that keeps the magnetization reversed. The gain grows with the length of the pad and is largest just above the critical torque, so it needs no more current than the inversion itself. Second, without input, the gas emits narrowband acoustic noise at the frequency and wavelength of the selected antimagnon. Together with the transmission, the power of this noise measures the chemical potential of the antimagnon gas. Third, up to 1\% above the critical torque, the backward group velocity of the antimagnons closes a feedback loop, and the pad emits a coherent SAW without input. These results point to tunable acoustic amplifiers and oscillators driven by spin-orbit torque and to acoustic detection of antimagnons.
\end{abstract}

\maketitle

Surface acoustic waves (SAWs) travel along the surface of a solid and decay within about one wavelength below it~\cite{Rayleigh1885,Royer2000}. Interdigital transducers (IDTs) launch and detect them on piezoelectric crystals such as LiNbO$_3$, and SAW filters and delay lines are standard components of radio-frequency front ends~\cite{White1965,Morgan2007}. These passive devices attenuate the signal, and an on-chip acoustic amplifier would compensate this loss~\cite{Hackett2023}. Such an amplifier needs a medium that returns energy to the wave, such as the drifting electrons of the acoustoelectric amplifier~\cite{Hutson1961,White1962,Hackett2023}. Magnets already add field control to SAW devices. A magnetostrictive film on the crystal absorbs the SAW when a spin wave matches its frequency and wave vector~\cite{Kittel1958,Weiler2011,Dreher2012}. This acoustic ferromagnetic resonance gives nonreciprocal SAW transmission in CoFeB~\cite{Kuss2020,Xu2020} and strong magnon-phonon coupling in SAW resonators~\cite{Hwang2024}. These magnets only absorb sound, however, and a magnet that amplifies it would combine acoustic gain with magnetic tunability.

A magnet that a spin current holds against its field, in the so-called inverted state, is a medium of this kind~\cite{Ozyilmaz2003,Kurebayashi2026,Karadza2026,Wang2026antimagnon}. Its spin waves lower the energy of the magnet and are called antimagnons~\cite{Harms2021,Harms2024,Yuan2022}. The torque sustains them as an incoherent gas with a chemical potential, as spin currents do for the magnons of normal films~\cite{Karadza2026,Romling2026,Bender2012,Demidov2017}. Antimagnons are predicted to amplify magnons, drive spin-wave lasing, create entangled pairs, protect chiral edge states, and enhance nonlinearities~\cite{Doornenbal2019,Harms2022,Sharma2026,HarmsLaser2024,Bassant2024pair,Kleinherbers2025,Gunnink2023,Liu2025antimagnon,Bassant2026nonlinear}. Phonons gain amplitude by magnetoelastic Klein scattering at an inverted magnet~\cite{Bassant2024Klein} and are predicted to form antimagnon-polarons with level attraction, whose growth could make a phonon laser~\cite{Wang2026polaron}. These works treat bulk waves. SAW devices and antimagnons, however, each supply what the other lacks. SAW technology is mature but passive, and the antimagnon gas holds gain but still lacks an on-chip probe of single modes. A SAW that crosses the antimagnon dispersion can join the two, as a gain medium for acoustic signal processing and as an electrical probe of the gas.

This Letter shows that a SAW picks one antimagnon out of this gas and releases its energy as sound. A SAW of given frequency has a fixed wavelength, and only one antimagnon matches both. Their coupling creates phonon-antimagnon pairs, which cost no energy because the antimagnon carries negative energy, so the SAW grows. As a result, a magnetic pad on the SAW path absorbs the SAW without current and amplifies it with current. Relative to this absorption, the amplification factor is about $1/(s-1)$, with $s$ the torque in units of the critical torque that keeps the magnetization reversed. Without input, the antimagnon gas emits narrowband acoustic noise at the frequency and wavelength of the selected antimagnon, and the power of this noise measures the chemical potential of the gas. The backward antimagnon and the forward SAW also feed each other, as in a backward-wave oscillator~\cite{Johnson1955}, so a pad longer than a threshold length emits a coherent SAW without input.

\begin{figure*}[t]
\centering
\includegraphics[width=\textwidth]{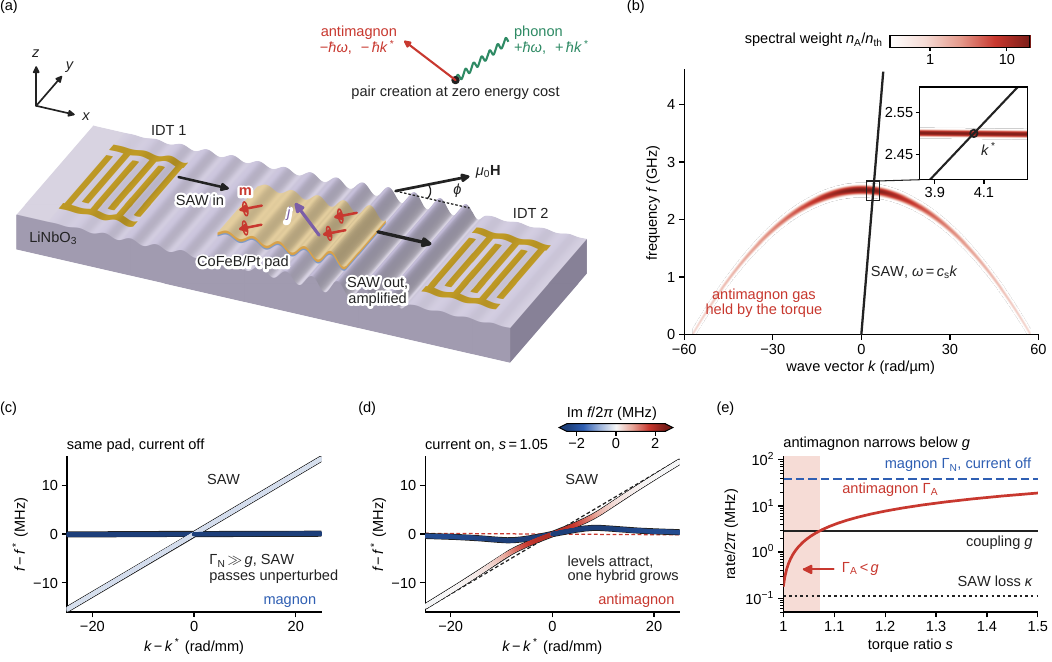}
\caption{A SAW picks one antimagnon. (a) Device, not to scale. The current $j$ in Pt holds the magnetization $\mathbf m$ against the field $\mu_0\mathbf H$ at the angle $\phi$ to $x$. (b) Spectral weight of the antimagnon gas at $s=1.05$ from Eqs.~(\ref{eq:disp}) and (\ref{eq:nA}), resolved to 80~MHz (8~MHz in the zoom). (c,d) Hybrid frequencies of Eq.~(\ref{eq:hyb}), each at its resonance field, with the uncoupled branches dashed. (e) Rates at $k^*$ versus $s$.}
\label{fig:1}
\end{figure*}

\textit{Model.}---A pad of Co$_{40}$Fe$_{40}$B$_{20}$ of thickness $d$ and length $L$, covered by Pt, sits on 128$^\circ$ Y-cut LiNbO$_3$ between two IDTs [Fig.~\ref{fig:1}(a)]. The SAW travels along $\hat x$, and the in-plane field $\mu_0H$ points along the unit vector $\hat h$ at the angle $\phi=45^\circ$ to $\hat x$, with $\mu_0$ the vacuum permeability. The interface anisotropy of CoFeB compensates its demagnetizing field near $d=1.2$~nm~\cite{Ikeda2010,Fulara2019,Kurebayashi2026}, so the spin waves precess circularly, as in Bi-substituted yttrium iron garnet (Bi:YIG)~\cite{Wang2026antimagnon,Karadza2026}. A current in Pt perpendicular to $\hat h$ exerts a damping-like torque that pushes the magnetization direction $\mathbf m$ toward $-\hat h$~\cite{Liu2011,Manchon2019}. The magnetization obeys
\begin{align}
\dot{\mathbf m}=&-\gamma\,\mathbf m\times\Big(\mu_0H\hat h+\frac{D}{\gamma}\nabla^2\mathbf m+\mu_0\mathbf h_{\rm me}\Big)\nonumber\\
&+\alpha\,\mathbf m\times\dot{\mathbf m}+\tau\,\mathbf m\times(\mathbf m\times\hat h),
\label{eq:llg}
\end{align}
with $\gamma$ the gyromagnetic ratio, $\alpha$ the Gilbert damping, $\tau$ the torque, $D=2\gamma A/M_{\rm s}$ the spin-wave stiffness set by the exchange stiffness $A$ and the saturation magnetization $M_{\rm s}$, and $\mathbf h_{\rm me}$ the magnetoelastic field of the SAW strain $\varepsilon_{ij}$~\cite{Kittel1958,Dreher2012}. In the thin film, $\varepsilon_{xx}$ dominates and drives $\mathbf m$ with an in-plane field of amplitude $B_1\varepsilon_{xx}\sin2\phi/\mu_0M_{\rm s}$ perpendicular to $\hat h$, with $B_1$ a magnetoelastic constant~\cite{Dreher2012,Kuss2020,SM}.

With the current off, $\tau=0$ and $\mathbf m=\hat h$, the normal state (N). With the current on, $\tau=s\alpha\wz$ with $s>1$ holds $\mathbf m$ at $-\hat h$, the inverted state (A)~\cite{Harms2021,Wang2026antimagnon}. Here $\wz=\gamma\mu_0H$ is the Larmor frequency, and the critical torque $\alpha\wz$ is the minimum torque that keeps the inverted state stable. Spin waves with wave vector $k$ along $\hat x$ precess about $\hat h$ in the same sense in both states, at the laboratory frequencies
\begin{equation}
\ON(k)=\wz+Dk^2,\qquad \OA(k)=\wz-Dk^2
\label{eq:disp}
\end{equation}
\cite{Harms2024,SM}. A quantum carries the energy $+\hbar\ON$ in the normal state and $-\hbar\OA$ in the inverted state, where it deviates from a magnetization that points against the field~\cite{Harms2021,Harms2024}. The waves with $|k|<\kc=(\wz/D)^{1/2}$, for which $\OA>0$ and the energy is negative, are the antimagnons. Their group velocity $d\OA/dk=-2Dk$ points against their phase velocity. Torque and damping relax them at the rate
\begin{equation}
\GA(k)=\alpha\left[(s-1)\wz+Dk^2\right],
\label{eq:GA}
\end{equation}
which vanishes for $k=0$ at the critical torque, $s=1$~\cite{Harms2021,SM}. The magnon of the normal state relaxes at $\GN=\alpha\ON$.

\begin{figure}[t]
\centering
\includegraphics[width=\columnwidth]{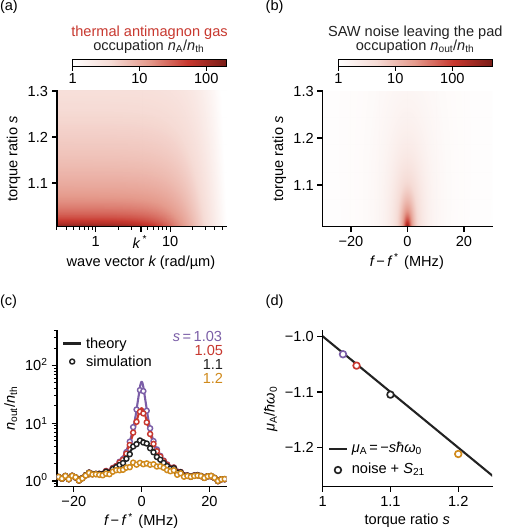}
\caption{The antimagnon gas emits narrowband noise at $f^*$. (a) Occupation of the gas from Eq.~(\ref{eq:nA}). (b) Occupation of the SAW leaving the pad from Eq.~(\ref{eq:emit}), for thermal phonons at the input. (c) Cuts of (b) and stochastic simulations. (d) Chemical potential recovered from the simulated noise and transmission, with the colors of (c).}
\label{fig:3}
\end{figure}

\begin{figure}[t]
\centering
\includegraphics[width=\columnwidth]{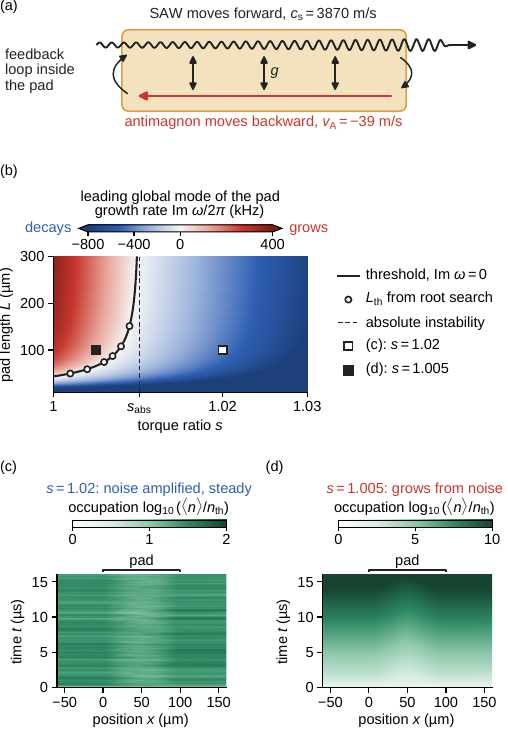}
\caption{Self-sustained SAW emission without an input wave. (a) Feedback loop. (b) Growth rate of the leading global mode, with $\sabs$ of Eq.~(\ref{eq:sabsM}). (c,d) SAW occupation in a 10-MHz band at $f^*$, summed over both directions and averaged over 24 realizations, for a 100-$\um$ pad seeded only by thermal noise. Away from the pad, $\langle n\rangle=2n_{\rm th}$. The linear model holds below about $10^5n_{\rm th}$ in each direction~\cite{SM}.}
\label{fig:4}
\end{figure}

We use $M_{\rm s}=1.1$~MA/m, $A=15$~pJ/m~\cite{Conca2013}, $\gamma=2\pi\times28$~GHz/T, $\alpha=0.015$~\cite{Lattery2018}, $d=1.2$~nm, and $B_1=7.15$~MJ/m$^3$, that is $B_1/M_{\rm s}=6.5$~T, for CoFeB/Pt on LiNbO$_3$~\cite{Kuss2020}. The Rayleigh wave travels at $\cs=3870$~m/s under the metallized pad and decays at the amplitude rate $\kappa=0.7\times10^6$~s$^{-1}$ near 2.5~GHz~\cite{Morgan2007,Slobodnik1976}. Unless stated otherwise, the pad is $L=50~\um$ long. We take all parameters at room temperature, $T=300$~K, which matters only for the noise in Figs.~\ref{fig:3} and \ref{fig:4}. These values give $D=4.8\times10^{-6}$~m$^2$/s, and for $\mu_0H=89.7$~mT, $\wz/2\pi=2.51$~GHz and $\kc=57$~rad/$\um$.

\textit{One crossing.}---The branch $\omega=\cs k$ of a SAW along $+\hat x$ rises from zero, while the antimagnon branch falls from $\wz$. The two branches therefore cross at exactly one wave vector
\begin{equation}
k^*=\frac{(\cs^2+4D\wz)^{1/2}-\cs}{2D}\simeq\frac{\wz}{\cs},
\label{eq:qstar}
\end{equation}
which is $k^*=4.06$~rad/$\um$ at $f^*=\cs k^*/2\pi=2.50$~GHz. The SAW line thus passes through the gas once [Fig.~\ref{fig:1}(b)], and the field selects which antimagnon it picks.

Linearizing Eq.~(\ref{eq:llg}) and the elastic equations at $k^*$ gives the phonon-magnon coupling rate~\cite{SM}
\begin{equation}
g=\frac{B_1\sin2\phi}{2}\,k^*\left(\frac{\gamma d}{\rho\,\cs\,\xi M_{\rm s}}\right)^{1/2},
\label{eq:g}
\end{equation}
with $\rho=4640$~kg/m$^3$ the density of LiNbO$_3$ and $\xi=6.9$ a shape factor of the Rayleigh wave, such that $\xi/k^*=1.7~\um\approx1.1\lambda$ is its effective depth, with $\lambda$ the SAW wavelength~\cite{Royer2000,SM}. This gives $g/2\pi=2.9$~MHz. The slowly varying amplitudes $b(x,t)$ of the SAW and $a(x,t)$ of the spin wave, taken relative to $e^{{\rm i}(k^*x-2\pi f^*t)}$ and normalized to quanta per unit length, obey~\cite{Kamra2015,SM}
\begin{align}
(\partial_t+\cs\partial_x+\kappa)\,b&=-{\rm i}g\,a,\nonumber\\
(\partial_t+v_\sigma\partial_x+\Gamma_\sigma+{\rm i}\delta)\,a&=-{\rm i}\sigma g\,b,
\label{eq:cmt}
\end{align}
with $v_\sigma$ the group velocity and $\Gamma_\sigma$ the linewidth of the spin wave, and $\delta=\gamma\mu_0(H-H_{\rm res})$ its detuning at $k^*$ from the SAW, with $H_{\rm res}$ the resonance field. The sign $\sigma$ is $+1$ in the normal state and $-1$ in the inverted state, and it expresses the negative energy of the antimagnon~\cite{Harms2022,Bassant2024Klein,Wang2026polaron}. The subscript $\sigma$ stands for N when $\sigma=+1$ and for A when $\sigma=-1$. At real wave vector, the hybrid frequencies follow from
\begin{equation}
(\omega-\cs k+{\rm i}\kappa)(\omega-\Omega_\sigma+{\rm i}\Gamma_\sigma)=\sigma g^2,
\label{eq:hyb}
\end{equation}
with $\Omega_\sigma$ the spin-wave branch of Eq.~(\ref{eq:disp}). In the normal state, $\GN/2\pi=37.5$~MHz exceeds $g$ thirteenfold, and the SAW passes the crossing almost unperturbed [Fig.~\ref{fig:1}(c)]. In the inverted state, the real parts of the two hybrids attract and meet at the crossing, a level attraction in which one hybrid grows in time [Fig.~\ref{fig:1}(d)]~\cite{Harder2018,Wang2026polaron}. Its exceptional points lie off the real axis because $\GA>\kappa$~\cite{SM}. Close to the critical torque, $\GA$ drops below $g$, for $s<1.07$ [Fig.~\ref{fig:1}(e)].

\begin{figure}[t]
\centering
\includegraphics[width=\columnwidth]{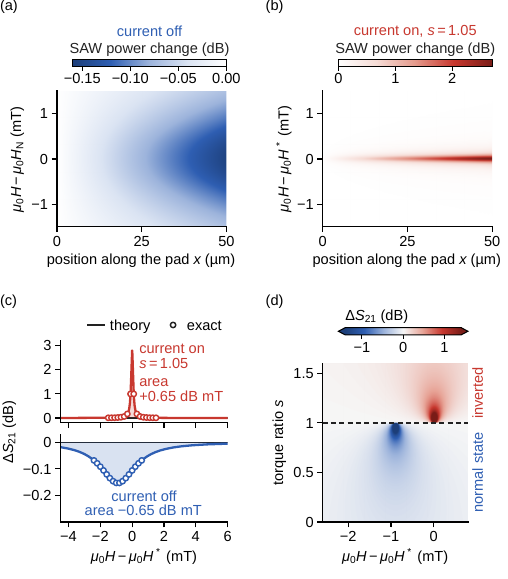}
\caption{The torque turns absorption into gain. (a,b) Change of the SAW power along the pad at $f^*$ from Eq.~(\ref{eq:cmt}) without $\kappa$, with fields measured from $\mu_0H_{\rm N}=88.84$~mT (a) and $\mu_0H^*=89.74$~mT (b). (c) $\Delta S_{21}$ from Eq.~(\ref{eq:gain}) and from (a,b) at $x=L$. (d) $\Delta S_{21}$ from Eq.~(\ref{eq:gain}), with $s=1$ dashed.}
\label{fig:2}
\end{figure}

\textit{Gain.}---A continuous SAW of frequency $\omega$ enters the pad at $x=0$. For $s=1.05$, the antimagnon decays within $\ell_{\rm A}=|\vA|/\GA=3.0~\um$, with $\vA=-2Dk^*$, and thus follows the SAW locally. Elimination of $a$ from Eq.~(\ref{eq:cmt}) gives the power gain per unit length~\cite{SM}
\begin{equation}
G(\omega)=-\sigma\,\frac{2g^2}{\cs}\,\frac{\Gamma_\sigma}{\Gamma_\sigma^2+\Delta^2}-\frac{2\kappa}{\cs},
\label{eq:gain}
\end{equation}
with $\Delta=\omega-\Omega_\sigma(\omega/\cs)$ the detuning of the SAW from the spin wave at the SAW wave vector $\omega/\cs$. The pad absorbs the SAW over a 2.7-mT wide field window with the current off [Fig.~\ref{fig:2}(a)] and amplifies it in a 0.15-mT window at the field $\mu_0H^*$ of the antimagnon crossing with the current on [Fig.~\ref{fig:2}(b)]. The change $\Delta S_{21}$ of the power transmission $|S_{21}|^2$ between the IDTs, in dB relative to the pad far from resonance, reaches 2.8~dB at $s=1.05$ from Eq.~(\ref{eq:gain}) and 2.7~dB in the exact solution of the finite pad~\cite{SM}, while the pad without current absorbs 0.15~dB [Fig.~\ref{fig:2}(c)]. The ratio of the two peaks equals $\GN/\GA\simeq1/(s-1)$~\cite{SM}. Below the inversion of the magnetic state, the torque narrows the magnon line and enhances the absorption~\cite{Demidov2017,Divinskiy2018}, and at $s=1$, absorption turns into gain [Fig.~\ref{fig:2}(d)].

The area under the gain or absorption line, the integral of $\Delta S_{21}$ over the field, follows from Eq.~(\ref{eq:gain}) as
\begin{equation}
\int\Delta S_{21}\,d(\mu_0H)=-\sigma\,\frac{10}{\ln10}\,\frac{2\pi g^2L}{\cs\gamma},
\label{eq:sum}
\end{equation}
which does not depend on the linewidth $\Gamma_\sigma$, equals $\pm0.65$~dB\,mT for the two states [Fig.~\ref{fig:2}(c)], and survives inhomogeneous broadening~\cite{SM}. Inverting the magnet thus reverses the sign of this area and keeps its magnitude, which identifies the negative energy of the antimagnon as the source of the gain.

\textit{Emission.}---Torque and thermal fluctuations keep each antimagnon mode at the occupation
\begin{equation}
n_{\rm A}=\frac{\kB T}{-\hbar\OA(k)-\mu_{\rm A}},\qquad \mu_{\rm A}=-s\hbar\wz,
\label{eq:nA}
\end{equation}
the Rayleigh-Jeans limit of the Bose-Einstein distribution with the chemical potential $\mu_{\rm A}$~\cite{Bender2012,Ruckriegel2015,SM}. Here $-\hbar\OA(k)<0$ is the antimagnon energy and $\kB$ the Boltzmann constant. Relative to the thermal phonon occupation $n_{\rm th}=\kB T/\hbar\omega$, the gas piles up near $k=0$ as $s\to1$ and reaches $n_{\rm A}/n_{\rm th}=\OA/[(s-1)\wz+Dk^{*2}]=18$ at $k^*$ for $s=1.05$ [Fig.~\ref{fig:3}(a)]. Each pair adds a phonon to the SAW and an antimagnon to the gas, so the gas also emits phonons spontaneously. Langevin terms in Eq.~(\ref{eq:cmt}) give the occupation of the SAW that leaves the pad~\cite{Clerk2010,SM},
\begin{equation}
n_{\rm out}=(n_{\rm in}+n_{\rm A})\,e^{GL}-n_{\rm A},
\label{eq:emit}
\end{equation}
with $n_{\rm in}$ the occupation of the incoming SAW and $G$ taken without the loss $\kappa$. With thermal phonons at the input, the noise spectrum of the pad shows a single line at $f^*$, whose width $\GA$ narrows as $s\to1$ and whose peak grows from $18\,n_{\rm th}$ at $s=1.05$, which corresponds to a noise temperature of $18\,T\approx5500$~K, to $510\,n_{\rm th}$ at $s=1.011$ [Fig.~\ref{fig:3}(b)]. The antimagnon at $-k^*$ emits an identical line toward the input IDT~\cite{SM}. Stochastic simulations reproduce the spectra [Fig.~\ref{fig:3}(c)]. For small gain, the area of the noise line above the thermal background equals $(n_{\rm A}+n_{\rm th})g^2L/\cs$ and, like Eq.~(\ref{eq:sum}), does not depend on the linewidth~\cite{SM}. Together with $S_{21}$, the noise spectrum therefore yields $n_{\rm A}$ and, through Eq.~(\ref{eq:nA}), the chemical potential, which the simulations recover within 1\% [Fig.~\ref{fig:3}(d)].

\textit{Oscillation.}---The antimagnon at $k^*$ travels against the SAW at $\vA=-39$~m/s and carries the pair process upstream, as the backward wave does in a backward-wave oscillator [Fig.~\ref{fig:4}(a)]~\cite{Johnson1955,Pierce1950}. A localized disturbance then either grows only while it drifts away, so that the signal at any fixed point eventually decays, a convective instability, or spreads upstream and downstream while it grows, so that the signal at every fixed point keeps growing, an absolute instability~\cite{Briggs1964,Bers1983,Huerre1990}. The second case occurs when the complex frequency $\omega_{\rm abs}$ at the pinch point of Eq.~(\ref{eq:hyb}), the complex wave vector at which the forward and the backward root merge, has a positive imaginary part. For $\vA<0$, this imaginary part, the growth rate at a fixed point, is~\cite{SM}
\begin{equation}
{\rm Im}\,\omega_{\rm abs}=\frac{2g(\cs|\vA|)^{1/2}-\cs\GA-|\vA|\kappa}{\cs+|\vA|},
\label{eq:pinch}
\end{equation}
which is positive for $1<s<\sabs$, with
\begin{equation}
\sabs=1+\frac{1}{\wz}\left[\frac{2g(\cs|\vA|)^{1/2}-|\vA|\kappa}{\alpha\cs}-Dk^{*2}\right].
\label{eq:sabsM}
\end{equation}
For our choice of parameters, $\sabs=1.010$. Near $\sabs$, the torque still damps every antimagnon mode, and each mode holds at most about $n_{\rm th}/(s-1)\approx100\,n_{\rm th}$, a thousand times less than a coherent SAW at the limit of the linear model~\cite{SM}. Computing the pad length $L$ at which the growth rate of the leading global mode of a finite pad changes sign shows that the pad emits a coherent SAW without input once $L$ exceeds a threshold length, which increases with increasing $s$ and diverges at $s=\sabs$ [Fig.~\ref{fig:4}(b)]~\cite{SM}. The global modes are the self-sustained eigenmodes of the whole pad, with no SAW entering at $x=0$ and no antimagnon entering at $x=L$~\cite{Huerre1990}. As $\GA\to0$, the threshold length approaches $(\pi/2)(\cs|\vA|)^{1/2}/g=34~\um$, the value of a lossless backward-wave oscillator~\cite{Johnson1955}, and time-domain simulations agree within 5\%~\cite{SM}. No input is needed, because thermal phonons always enter the pad. A pad shorter than the threshold length amplifies them once, as in Fig.~\ref{fig:3}, and they leave. In a pad longer than the threshold length, they seed the growing global mode. Simulations of a 100-$\um$ pad seeded by thermal noise show both cases [Fig.~\ref{fig:4}(c,d)]~\cite{SM}. At $s=1.005$, this pad exceeds the threshold length of 66~$\um$. The channel at $-k^*$ mirrors that at $+k^*$, so the pad emits along $+\hat x$ and $-\hat x$ alike. At $s=1.02$, the SAW leaving each end stays at about $28\,n_{\rm th}$. At $s=1.005$, it grows by a factor of $e$ every 0.8~$\upmu$s and reaches $10^5n_{\rm th}$, about 4~nW in each direction, after about 5~$\upmu$s. The summed precession of the antimagnons at $\pm k^*$ then reaches about 0.1~rad, where the linear model ends and nonlinear damping limits the amplitude~\cite{Karadza2026,SM}. The field tunes the frequency $f^*$.

\textit{Device.}---For a torque efficiency of 0.08, $s=1.05$ needs a Pt current density of $7\times10^6$~A/cm$^2$~\cite{Liu2011,Manchon2019,SM}, below the $1.2\times10^7$~A/cm$^2$ that inverts Bi:YIG~\cite{Wang2026antimagnon,Karadza2026}, and spin-transfer torque already inverts nearly isotropic CoFeB films~\cite{Kurebayashi2026}. A 20-$\upmu$s current pulse, longer than the response times of the amplifier, $1/\GA\approx80$~ns, and of the oscillator, about 5~$\upmu$s [Fig.~\ref{fig:4}(d)], heats the pad by only about 7~K~\cite{SM}. Effects beyond the model leave the crossing at $k^*$ in place~\cite{SM}. SAW reflections at the pad edges stay below $-37$~dB and add no feedback. Antimagnons that reflect there move to the branch at $-k^*$ and, near $s=1$, link the two directions into a loop that lowers the threshold length. The dipolar field shifts the resonance at $k^*$ by 0.8~mT and lowers $|\vA|$ to 6~m/s but keeps $\sabs$ at 1.010~\cite{Kalinikos1986,SM}. In the linear model, it also makes spin waves with $\mathbf k\parallel\mathbf m$ grow for $s<1.018$ and a narrow band near $\kc\approx14k^*$ grow at any $s$, so the inverted state relies on nonlinear damping, as in the experiments that observe it~\cite{Wang2026antimagnon,Kurebayashi2026,Karadza2026}.

In summary, the phonon-antimagnon pairs created at the single crossing of a SAW with the antimagnon gas turn acoustic absorption into gain, make the gas emit narrowband noise at $f^*$, and let the pad emit a coherent SAW without input. SAW devices thus give electrical access to antimagnons, complementary to Brillouin light scattering~\cite{Wang2026antimagnon}, and inverted magnets provide acoustic gain without a semiconductor~\cite{Hackett2023}.

\bibliography{references}

\end{document}